\documentclass[a4paper,onecolumn,11pt,unpublished,nopdfoutputerror]{quantumarticle}
\pdfoutput=1
\usepackage[utf8]{inputenc}
\usepackage[T1]{fontenc}
\usepackage{amsmath,amssymb,amsthm,mathtools}
\usepackage{booktabs,array}
\usepackage{xcolor}
\usepackage{microtype}
\usepackage{xurl}
\usepackage[numbers,sort&compress]{natbib}
\usepackage{hyperref}
\usepackage[capitalise,noabbrev]{cleveref}

\newtheorem{theorem}{Theorem}
\newtheorem{proposition}[theorem]{Proposition}
\newtheorem{lemma}[theorem]{Lemma}
\newtheorem{corollary}[theorem]{Corollary}
\theoremstyle{definition}
\newtheorem{definition}[theorem]{Definition}

\newcommand{\F}{\mathbb{F}_2}
\newcommand{\C}{\mathbb{C}}
\renewcommand{\deg}{\operatorname{deg}}
\newcommand{\Lines}{\mathcal{L}}
\newcommand{\tr}{\operatorname{tr}}
\newcommand{\sgn}{\operatorname{sgn}}
\newcommand{\viol}{\operatorname{viol}}
\newcommand{\spec}{\operatorname{spec}}
\newcommand{\W}[1]{W(#1,2)}
\newcommand{\Qp}[1]{Q^{+}(#1,2)}
\newcommand{\Qm}[1]{Q^{-}(#1,2)}
\newcommand{\ket}[1]{\lvert #1\rangle}
\newcommand{\bra}[1]{\langle #1\rvert}
\newcommand{\ev}[1]{\langle #1\rangle}
\newcommand{\proj}[1]{\lvert #1\rangle\langle #1\rvert}
\newcommand{\Vs}{V^{\ast}}
\newcommand{\lname}[1]{\texttt{#1}}

\begin{document}

\title{Contextuality degrees of multi-qubit Pauli\protect\newline configurations as cubic traces}

\author{Wordson Robert}
\affiliation{Department of Mathematics and Statistics, Indian Institute of Science Education and Research Kolkata,
Mohanpur 741246, India}
\orcid{0009-0001-7340-5530}

\author{Savith Arivudai Nambi}
\affiliation{Department of Physical Sciences, Indian Institute of Science Education and Research Kolkata,
Mohanpur 741246, India}

\author{C.~Jerin Mahibha}
\affiliation{Meenakshi Sundararajan Engineering College, Chennai, India}

\author{Metod Saniga}
\affiliation{Astronomical Institute, Slovak Academy of Sciences, SK-05960 Tatransk\'a Lomnica, Slovak Republic}

\maketitle

\begin{abstract}
The contextuality degree of a configuration of $N$-qubit Pauli observables is the smallest number of contexts
whose signs no noncontextual assignment of values can reproduce. As observed by Jonah, for every configuration that
contains all the contexts formed by its observables, the number of contexts violated by an assignment $g$ equals half
the number of contexts minus $\tr(M_g^3)/(12\cdot2^N)$, where $M_g$ is the sum of the observables weighted by the values that $g$
gives them. The degree is therefore fixed by the largest cubic trace of a signed sum of Pauli operators, and the
noncontextual bound of the associated parity inequality is the largest normalised third moment of such a sum.
We give a self-contained account of this identity and of its consequences. Bounding the moment gives a lower bound
on the degree of every such configuration; the bound is attained exactly when some pure state has Pauli expectation
values of constant modulus on the configuration and zero off it, and the optimal assignments are then the sign patterns
of these states. This explains the degrees $63$ of the three-qubit
symplectic polar space, $315$ of the four-qubit hyperbolic quadric and $480$ of a five-qubit configuration of $496$
observables, and it shows that the tolerated error per context of the $N$-qubit symplectic polar space tends to
one, exceeding $0.755$ at six qubits. In the other direction, the four-qubit degree $1575$ forces every four-qubit
pure state to satisfy $\sum_{P\ne I}|\ev{P}|\le21+16\sqrt6$, a bound that is attained. Cubic traces and spectra of
optimal or best known assignments are given for configurations of two to six qubits.
\end{abstract}

\section{Introduction}

Pauli observables give the most economical witnesses of the Kochen--Specker theorem~\cite{KochenSpecker1967}. The
Peres--Mermin square~\cite{Peres1990,Mermin1990} arranges nine two-qubit observables into six triples of commuting
observables, its contexts, with products $\pm I$ chosen so that no assignment of fixed values $\pm1$ to the nine
observables reproduces all six signs. De~Boutray, Holweck, Giorgetti, Masson and Saniga~\cite{deBoutray2022}
measured how far such a configuration is from being classical by its \emph{contextuality degree}, the least number of
contexts on which a noncontextual assignment must fail. The degree governs the robustness of the corresponding
state-independent test: the noncontextual bound of the parity inequality of a configuration with $|\Lines|$
contexts is $|\Lines|-2\deg$, and the tolerated error per context is
$\varepsilon=2\deg/|\Lines|$~\cite{TLC2022,MullerSaniga2026}.

Degrees have been computed with SAT solvers for two and three qubits~\cite{deBoutray2022,Muller2024}, where the
unsatisfied contexts of the three-qubit space form a split Cayley hexagon~\cite{Saniga2025}, and bounded from above
by a heuristic for four to six qubits~\cite{Muller2025}. Several four- and five-qubit values have since been settled
by computer-assisted proofs~\cite{LiGuptaGanesh2026,LiGuptaGanesh2026v2,Jonah2026,Ye2026}. These methods treat one
configuration at a time, and their cost grows quickly with the number of contexts, which for the $N$-qubit
symplectic polar space is $(4^N-1)(4^N-4)/12$.

The results below rest on one identity, \cref{thm:trace}. For a configuration $X$ that contains every context among
its observables and an assignment $g:X\to\{\pm1\}$, the number of violated contexts is
\[
  \viol(g)=\frac{|\Lines_X|}{2}-\frac{\tr(M_g^3)}{12\cdot2^N},\qquad M_g=\sum_{a\in X}g(a)P_a .
\]
The trace of $M_g$ vanishes and the trace of $M_g^2$ does not depend on $g$, so the combinatorial problem is carried
entirely by the third moment of one Hermitian matrix. Four consequences follow with short proofs.
\begin{enumerate}
\item A lower bound on the degree of every such configuration in terms of the numbers of observables, contexts and
qubits (\cref{prop:spectral}).
\item An exact description of the cases where this bound is attained: some pure state has $|\ev{P_a}|$ constant on
the configuration and $\ev{P_a}=0$ off it, and the optimal assignments are its sign patterns (\cref{thm:tight}).
Hoggar's symmetric informationally complete measurement gives $\deg\W5=63$ in this way, an explicit real
four-qubit state gives $\deg\Qp7=315$, and a five-qubit configuration of $496$ observables has degree exactly $480$.
\item For the symplectic polar space, $\tfrac12-\deg/|\Lines|\le\sqrt{2^N+1}/(2^N+2)$, so the tolerated error per
context tends to one (\cref{cor:W}).
\item Conversely, a degree bounds the Pauli $\ell_1$ norm of states. With $\deg\W7=1575$ this gives the exact
maximum $21+16\sqrt6$ of $\sum_{P\ne I}|\ev{P}|$ over four-qubit pure states (\cref{cor:magic}).
\end{enumerate}
The identity, the bound of \cref{prop:spectral} and its equality case for the symplectic polar spaces and the
quadrics, together with the closed form of \cref{cor:W}, are due to Jonah~\cite{JonahJ2}, who also found the operator
$M_g$ of an optimal three-qubit assignment and its spectrum~\cite{Jonah2026}. Donahue proved the bound and its equality
case for arbitrary sets of observables, formalised them in Lean, and found the degree $480$ of the five-qubit
configuration of \cref{sec:five}~\cite{Donahue2026}. Item~4 rests on \cref{lem:cubic,prop:magic}; Ye~\cite{Ye2026} first proved its four-qubit bound, rounded up to $60.1919$, in
Lean, and observed numerically that it is attained.
\Cref{sec:examples} evaluates the identity on configurations of two to six qubits, summarised in
\cref{tab:examples}.

\section{Definitions and notations}\label{sec:defs}

\paragraph{Pauli observables.} An $N$-qubit Pauli observable is labelled, up to sign, by a vector
$p=(x\,|\,z)\in\F^{2N}$, and we use the Hermitian representative
\[
  P_p=i^{\,x\cdot z}\,X^{x_1}Z^{z_1}\otimes\cdots\otimes X^{x_N}Z^{z_N},
\]
where $x\cdot z$ counts the positions with $x_k=z_k=1$, that is, the factors $Y$. We write $d=2^N$, $V=\F^{2N}$
and $\Vs=V\setminus\{0\}$. Two observables commute if and only if $\omega(p,q)=x\cdot z'+z\cdot x'\bmod2$ vanishes,
$P_pP_q$ is a power of $i$ times $P_{p+q}$, and $\tr(P_pP_q)$ equals $d$ if $p=q$ and $0$ otherwise. The $d^2$
operators $P_p$ therefore form an orthogonal basis of the complex $d\times d$ matrices, and for every unit vector $v$
\begin{equation}\label{eq:complete}
  \proj v=\frac1d\sum_{p\in V}\bra vP_p\ket v\,P_p,\qquad \sum_{p\in V}\bra vP_p\ket v^2=d ;
\end{equation}
the second identity follows from the first by taking the trace against $\proj v$.

\paragraph{Contexts.} A \emph{line} is a set $\ell=\{a,b,c\}$ of three distinct non-zero labels with $a+b+c=0$ and
$\omega(a,b)=0$. Its three observables commute, and $P_aP_bP_c=\chi(\ell)\,I$ with a sign $\chi(\ell)=\pm1$ that does
not depend on the order of the factors; equivalently, $P_aP_b=\chi(\ell)P_c$. Lines are the contexts of all
configurations considered here, and the lines of $V$ are the lines of the symplectic polar space $\W{2N-1}$.

\paragraph{Induced configurations.} For a set $X\subseteq\Vs$, the \emph{induced configuration} has the points of
$X$ and \emph{all} lines contained in $X$, whose set we denote by $\Lines_X$. The full space $\Vs$ induces
$\W{2N-1}$. A quadratic form $q$ on $V$ with $q(a+b)=q(a)+q(b)+\omega(a,b)$ defines a quadric, whose points are the
non-zero zeros of $q$; it is induced as well, because the sum of two commuting zeros is a zero. We use
$q^+(x|z)=x\cdot z$, whose zeros are the real symmetric Pauli observables, and $q^-(x|z)=x\cdot z+x_1+z_1$, and write
$\Qp{2N-1}$ and $\Qm{2N-1}$ for the hyperbolic and the elliptic quadric.

\paragraph{Degree and tolerated error.} An assignment is a map $g:X\to\{\pm1\}$. It \emph{violates} a line
$\ell=\{a,b,c\}$ if $g(a)g(b)g(c)\ne\chi(\ell)$, and $\viol(g)$ denotes the number of violated lines. The
\emph{contextuality degree} is $\deg X=\min_g\viol(g)$, and the \emph{tolerated error per context} is
$\varepsilon(X)=2\deg X/|\Lines_X|$. A random assignment violates each line with probability $\tfrac12$, so
$\deg X\le|\Lines_X|/2$ and $\varepsilon\le1$. Writing $\ev{abc}_\ell$ for the expectation of the product of the
three outcomes measured on a line, every noncontextual hidden-variable model satisfies
\begin{equation}\label{eq:witness}
  \beta=\sum_{\ell\in\Lines_X}\chi(\ell)\,\ev{abc}_\ell\ \le\ b(X)=\max_g\sum_{\ell\in\Lines_X}\chi(\ell)\,g(a)g(b)g(c)
  =|\Lines_X|-2\deg X,
\end{equation}
while quantum mechanics gives $\beta=|\Lines_X|$ in every state~\cite{TLC2022,MullerSaniga2026}.

\section{The trace identity}\label{sec:trace}

\begin{theorem}[trace identity]\label{thm:trace}
Let $X\subseteq\Vs$, let $g:X\to\{\pm1\}$ and put $M_g=\sum_{a\in X}g(a)P_a$. Then
\begin{equation}\label{eq:first}
  \sum_{\ell=\{a,b,c\}\in\Lines_X}\chi(\ell)\,g(a)g(b)g(c)=\frac{\tr(M_g^3)}{6d},
\end{equation}
and consequently
\begin{equation}\label{eq:trace}
  \viol(g)=\frac{|\Lines_X|}{2}-\frac{\tr(M_g^3)}{12d},\qquad
  \deg X=\frac{|\Lines_X|}{2}-\frac{1}{12d}\max_g\tr(M_g^3).
\end{equation}
\end{theorem}

\begin{proof}
Expanding the cube gives $\tr(M_g^3)=\sum_{a,b,c\in X}g(a)g(b)g(c)\tr(P_aP_bP_c)$. The product $P_aP_bP_c$ is a power
of $i$ times $P_{a+b+c}$, so its trace vanishes unless $c=a+b$, and since $c\ne0$ this forces $a\ne b$. The sum
therefore runs over ordered pairs $(a,b)$ of distinct elements of $X$ with $a+b\in X$. If $\omega(a,b)=1$, then
$P_aP_b=-P_bP_a$, so the pairs $(a,b)$ and $(b,a)$ contribute opposite traces with the same weight
$g(a)g(b)g(a+b)$ and cancel. If $\omega(a,b)=0$, then $\ell=\{a,b,a+b\}$ is a line contained in $X$, hence a line
of the induced configuration, and $\tr(P_aP_bP_{a+b})=\chi(\ell)\tr(P_{a+b}^2)=d\,\chi(\ell)$. Each line arises from
exactly six ordered pairs, all with the same sign and the same weight, which proves~\eqref{eq:first}. A satisfied
line contributes $+1$ to the left-hand side and a violated one $-1$, so the left-hand side equals
$|\Lines_X|-2\viol(g)$.
\end{proof}

The left-hand side of~\eqref{eq:first} is the value of the parity witness~\eqref{eq:witness} in the deterministic
model $g$, so
\begin{equation}\label{eq:bound}
  b(X)=\frac{1}{6d}\max_g\tr(M_g^3),\qquad
  \varepsilon(X)=1-\frac{\max_g\tr(M_g^3)}{6d\,|\Lines_X|}.
\end{equation}
The first two moments carry no information about $g$: $\tr M_g=0$, and $\tr M_g^2=d\,|X|$ by orthogonality of the
$P_a$. The degree depends on the third moment alone. Since $\viol(g)$ is also the energy of the classical
three-spin Hamiltonian $\sum_\ell\tfrac12\bigl(1-\chi(\ell)g(a)g(b)g(c)\bigr)$, identity~\eqref{eq:trace} expresses
its ground-state energy as an extremal cubic moment of a quantum operator.

\section{Consequences}\label{sec:consequences}

\subsection{A lower bound for every induced configuration}

\begin{proposition}[spectral bound]\label{prop:spectral}
Let $X\subseteq\Vs$ have $n$ elements, let $d=2^N$ and $F=dn$, and let $\Lambda>0$ satisfy
$\Lambda\ge\lambda_{\max}(M_g)$ for every assignment $g$. Then
\[
  \deg X\ \ge\ \frac{|\Lines_X|}{2}-\frac{B(\Lambda)}{12d},\qquad B(\Lambda)=\Lambda F-\frac{F^2}{d\Lambda}.
\]
The value $\Lambda=\sqrt{n(d-1)}$ is admissible, and then
\begin{equation}\label{eq:spectral}
  \deg X\ \ge\ \frac{|\Lines_X|}{2}-\frac{n^{3/2}(d-2)}{12\sqrt{d-1}} .
\end{equation}
\end{proposition}

\begin{proof}
Fix $g$ and write $M=M_g$. For a unit vector $v$ put $e_a=\bra vP_a\ket v$. By Cauchy--Schwarz and the second
identity in~\eqref{eq:complete}, whose term $p=0$ equals $1$,
\[
  \bra vM\ket v\le\sum_{a\in X}|e_a|\le\sqrt n\,\Bigl(\sum_{a\ne0}e_a^2\Bigr)^{1/2}=\sqrt{n(d-1)},
\]
so $\Lambda=\sqrt{n(d-1)}$ is admissible. For every real $\mu$, the matrix $\Lambda I-M$ is positive semidefinite and
$M+\mu I$ is Hermitian, hence $\tr\bigl[(\Lambda I-M)(M+\mu I)^2\bigr]\ge0$. With $\tr M=0$ and $\tr M^2=F$ this
reads $\tr M^3\le(\Lambda-2\mu)F+d\Lambda\mu^2$, and the choice $\mu=F/(d\Lambda)$ gives $\tr M^3\le B(\Lambda)$.
Identity~\eqref{eq:trace} turns this into the first inequality. For $\Lambda^2=n(d-1)$ one finds
$B(\Lambda)=dn\Lambda\bigl(1-\tfrac1{d-1}\bigr)=d\,n^{3/2}(d-2)/\sqrt{d-1}$.
\end{proof}

Since $B$ is increasing in $\Lambda$, the best bound of this form uses the smallest admissible $\Lambda$, which is
the largest value of $\sum_{a\in X}|\ev{P_a}_v|$ over unit vectors $v$: the inequality above shows that this value
is admissible, and choosing $g$ as the sign pattern of a maximising $v$ shows that no smaller value is. The
best possible spectral bound is therefore governed by a Pauli $\ell_1$ norm. Taken over all Pauli observables, this
$\ell_1$ norm is the stabiliser norm behind the stabiliser R\'enyi entropy of order
$\tfrac12$~\cite{LeoneOlivieroHamma2022}, a measure of magic.

\subsection{When the bound is exact: Pauli-flat states}

\begin{definition}
A unit vector $\psi\in\C^d$ is \emph{Pauli-flat on $X$} if $|\ev{P_a}_\psi|$ takes the same value for all $a\in X$ and
$\ev{P_a}_\psi=0$ for all $a\in\Vs\setminus X$.
\end{definition}

By~\eqref{eq:complete} the common value is $\gamma=\sqrt{(d-1)/n}$. A state that is Pauli-flat on all of $\Vs$ has
$|\ev{P}|^2=1/(d+1)$ for every non-identity Pauli observable, so it is a fiducial vector of a symmetric informationally
complete measurement covariant under the $N$-qubit Pauli group.

\begin{theorem}[equality case]\label{thm:tight}
Let $X\subseteq\Vs$ have $n\ge1$ elements. The bound~\eqref{eq:spectral} is an equality if and only if some pure
state is Pauli-flat on $X$. In that case the optimal assignments are exactly the sign patterns
$g(a)=\sgn\ev{P_a}_\psi$ of the states $\psi$ that are flat on $X$, and for each of them
\begin{equation}\label{eq:flat}
  M_g=\frac{d\,\proj\psi-I}{\gamma},\qquad
  \spec M_g=\Bigl\{\frac{d-1}{\gamma},\Bigl(-\frac1\gamma\Bigr)^{d-1}\Bigr\},\qquad \gamma=\sqrt{\frac{d-1}{n}} .
\end{equation}
\end{theorem}

\begin{proof}
Let $\psi$ be flat on $X$ and $g(a)=\ev{P_a}_\psi/\gamma$. The first identity in~\eqref{eq:complete} gives
$d\proj\psi=I+\sum_{a\in X}\ev{P_a}_\psi P_a=I+\gamma M_g$, which is~\eqref{eq:flat}. Hence
$\tr M_g^3=\bigl((d-1)^3-(d-1)\bigr)/\gamma^3=d\,n^{3/2}(d-2)/\sqrt{d-1}$, and by~\eqref{eq:trace} the assignment $g$
violates exactly the number of lines on the right of~\eqref{eq:spectral}. As no assignment violates fewer, equality
holds and $g$ is optimal.

Conversely, suppose equality holds and let $g$ be optimal. Put $M=M_g$, $\Lambda=\sqrt{n(d-1)}$ and
$\mu=F/(d\Lambda)=n/\Lambda$. Equality forces $\tr\bigl[(\Lambda I-M)(M+\mu I)^2\bigr]=0$ in the proof of
\cref{prop:spectral}. With $A=\Lambda I-M\succeq0$ and $B=M+\mu I$, the positive semidefinite matrix $BAB$ has zero
trace, so $BAB=0$, hence $A^{1/2}B=0$ and $AB=0$:
\[
  (\Lambda I-M)(M+\mu I)=0 .
\]
The matrix $R=(M+\mu I)/(\Lambda+\mu)$ thus satisfies $R^2=R$, so it is an orthogonal projection, of rank
$\tr R=d\mu/(\Lambda+\mu)=1$ because $\Lambda^2+n=nd$. Hence $R=\proj\psi$ for a unit vector $\psi$ and
$M=(\Lambda+\mu)\proj\psi-\mu I$. Comparing the coefficients of $P_a$ for $a\ne0$ gives
$(\Lambda+\mu)\ev{P_a}_\psi=\tr(MP_a)$, which equals $d\,g(a)$ for $a\in X$ and $0$ otherwise. Thus
$\ev{P_a}_\psi=d\,g(a)/(\Lambda+\mu)=\pm\gamma$ on $X$ and $0$ off $X$: the state $\psi$ is flat and $g$ is its sign
pattern.
\end{proof}

In the equality case an optimal noncontextual assignment is the sign pattern of a state that maximises the Pauli
$\ell_1$ norm on $X$: by the proof of \cref{prop:spectral}, no state exceeds $\sqrt{n(d-1)}$, and a flat state
attains it.

\subsection{The symplectic polar space}

\begin{corollary}\label{cor:W}
For every $N\ge2$, with $d=2^N$,
\[
  \frac{\deg\W{2N-1}}{|\Lines|}\ \ge\ \frac12-\frac{\sqrt{d+1}}{d+2},\qquad
  \varepsilon\bigl(\W{2N-1}\bigr)\ \ge\ 1-\frac{2\sqrt{d+1}}{d+2}.
\]
Equality holds for $N=3$ and for no other $N\ge2$.
\end{corollary}

\begin{proof}
A non-zero $a$ can be chosen in $d^2-1$ ways and $b\in a^\perp\setminus\{0,a\}$ in $d^2/2-2$ ways, and each line arises
from six ordered pairs $(a,b)$, so $|\Lines|=(d^2-1)(d^2-4)/12$. With $n=d^2-1$,
\[
  \frac{n^{3/2}(d-2)}{12\sqrt{d-1}\,|\Lines|}=\frac{(d^2-1)^{1/2}(d-2)}{\sqrt{d-1}\,(d^2-4)}=\frac{\sqrt{d+1}}{d+2},
\]
and~\eqref{eq:spectral} gives both inequalities. By \cref{thm:tight}, equality holds exactly when a symmetric
informationally complete measurement covariant under the $N$-qubit Pauli group exists. Such measurements exist for
three qubits~\cite{Hoggar1998} and, among $N\ge2$, for no other number of qubits~\cite{GodsilRoy2009}.
\end{proof}

The tolerated error per context of $\W{2N-1}$ thus tends to one, with a deficit of at most $2^{1-N/2}$. For six
qubits, $\varepsilon(\W{11})\ge1-2\sqrt{65}/66>0.755$. This exceeds the value $0.707$ of the best configurations
found in~\cite{MullerSaniga2026}, which have tens of observables rather than thousands.

\subsection{Tensor products}

For the full space it is convenient to include the identity. For $h:V\to\{\pm1\}$ with $h(0)=1$ put
$m_h=\sum_{a\in V}h(a)P_a=I+M_{h|\Vs}$ and $\tau(h)=\tr(m_h^3)/d$. Expanding $(I+M)^3$ with $\tr M=0$ and
$\tr M^2=d(4^N-1)$, \cref{thm:trace} becomes
\begin{equation}\label{eq:tau}
  \viol(h|_{\Vs})=\frac{|\Lines|}{2}-\frac{\tau(h)-3\cdot4^N+2}{12}\qquad\text{on }\W{2N-1}.
\end{equation}

\begin{proposition}\label{prop:tensor}
Let $h_1$ and $h_2$ be maps on $N_1$ and $N_2$ qubits, both equal to $1$ at $0$, and define $h$ on $N_1+N_2$ qubits by
$h\bigl((x_1x_2\,|\,z_1z_2)\bigr)=h_1(x_1|z_1)\,h_2(x_2|z_2)$. Then $m_h=m_{h_1}\otimes m_{h_2}$ and
$\tau(h)=\tau(h_1)\,\tau(h_2)$.
\end{proposition}

\begin{proof}
The number of factors $Y$ is additive under concatenation of labels, so
$P_{(x_1x_2|z_1z_2)}=P_{(x_1|z_1)}\otimes P_{(x_2|z_2)}$; summing gives $m_h=m_{h_1}\otimes m_{h_2}$. The trace of a
tensor product is the product of the traces, and $d=d_1d_2$.
\end{proof}

\subsection{Degrees bound magic}

Read in the other direction, the identity turns a lower bound on a degree into an upper bound on the third moment
of every $M_g$. As the first two moments are fixed, this caps the largest eigenvalue, and with it the Pauli $\ell_1$
norm of every state.

The next lemma is the lower-bound counterpart of Okumura's inequality for the largest value of a list with
prescribed first two moments~\cite{Okumura1974}, which Jonah and Donahue use to prove \cref{prop:spectral}
in~\cite{JonahJ2,Donahue2026}.

\begin{lemma}\label{lem:cubic}
Let $x_1,\dots,x_k$ be real numbers, $k\ge2$, with mean $m$ and variance $\sigma^2=\frac1k\sum_i(x_i-m)^2$, and put
$\alpha=m+\sigma/\sqrt{k-1}$ and $\beta=m-\sigma\sqrt{k-1}$. Then
\[
  \sum_ix_i^3\ \ge\ (k-1)\alpha^3+\beta^3=k\,m^3+3k\,m\sigma^2-\frac{k(k-2)}{\sqrt{k-1}}\,\sigma^3 ,
\]
with equality if and only if $k-1$ of the numbers equal $\alpha$ and one equals $\beta$.
\end{lemma}

\begin{proof}
For each $j$, Cauchy--Schwarz gives
$(x_j-m)^2=\bigl(\sum_{i\ne j}(x_i-m)\bigr)^2\le(k-1)\sum_{i\ne j}(x_i-m)^2=(k-1)\bigl(k\sigma^2-(x_j-m)^2\bigr)$,
so $(x_j-m)^2\le(k-1)\sigma^2$ and $x_j\ge\beta$. The cubic $p(x)=(x-\alpha)^2(x-\beta)$ is non-negative on
$[\beta,\infty)$, so $\sum_ip(x_i)\ge0$, and $\sum_ip(x_i)$ is $\sum_ix_i^3$ plus a combination of $\sum_ix_i^2$,
$\sum_ix_i$ and $k$. The list of $k-1$ copies of $\alpha$ and one $\beta$ has the same mean and variance and gives
$\sum p=0$, so $\sum_ix_i^3$ is at least its value $(k-1)\alpha^3+\beta^3$. Equality forces every $x_i$ to be a root of
$p$, and the mean then fixes the multiplicities. Expanding $(k-1)\alpha^3+\beta^3$ gives the closed form.
\end{proof}

\begin{proposition}\label{prop:magic}
Let $X\subseteq\Vs$ have $n$ elements, $d=2^N\ge4$, $F=dn$, and suppose $\deg X\ge\delta$. Put
$T=12d\bigl(|\Lines_X|/2-\delta\bigr)$ and, for $0\le E\le E_1=\sqrt{F(d-1)/d}$,
\[
  G(E)=\frac{d(d+1)}{(d-1)^2}\,E^3-\frac{3F}{d-1}\,E-\frac{d-3}{\sqrt{(d-1)(d-2)}}\Bigl(F-\frac{d}{d-1}\,E^2\Bigr)^{3/2}.
\]
If $E^*\in[E_0,E_1]$, where $E_0=\sqrt{F(d-1)/(d(d+1))}$, satisfies $G(E^*)=T$, then every pure state $\psi$ satisfies
$\sum_{a\in X}|\ev{P_a}_\psi|\le E^*$.
\end{proposition}

\begin{proof}
Given $\psi$, let $g(a)=\sgn\ev{P_a}_\psi$, with either sign where the expectation vanishes. Then
$\sum_{a\in X}|\ev{P_a}_\psi|=\bra\psi M_g\ket\psi\le E$, where $E$ is the largest eigenvalue of $M_g$. The other
$k=d-1$ eigenvalues have sum $-E$ and sum of squares $F-E^2$, so their mean is $m=-E/k$ and $k\sigma^2=F-dE^2/k$.
Non-negativity of the variance gives $E\le E_1$. \Cref{lem:cubic} gives $\tr M_g^3\ge E^3+km^3+3km\sigma^2-
k(k-2)\sigma^3/\sqrt{k-1}$, which is $G(E)$, and $\tr M_g^3\le T$ because $\viol(g)\ge\delta$ and~\eqref{eq:trace}.
Hence $G(E)\le T$. On $(E_0,E_1)$ the function $G$ is strictly increasing: the derivative of its first two terms,
$3d(d+1)E^2/(d-1)^2-3F/(d-1)$, is positive for $E>E_0$, and its last term is increasing because the bracket decreases.
If $E>E^*$, then $G(E)>G(E^*)=T$, a contradiction. Hence $E\le E^*$.
\end{proof}

\begin{corollary}\label{cor:magic}
\begin{enumerate}
\item Every four-qubit pure state satisfies $\sum_{P\ne I}|\ev{P}|\le21+16\sqrt6\approx60.19$, and some state attains
this value. Equivalently, the largest stabiliser norm $\sum_P|\ev P|$ of a four-qubit pure state is $22+16\sqrt6$, and
the largest stabiliser R\'enyi entropy of order $\tfrac12$ is $2\log_2\bigl((22+16\sqrt6)/16\bigr)\approx3.871$.
\item Every five-qubit pure state satisfies $\sum_{a\in\Qp9}|\ev{P_a}|\le45+56\sqrt2\approx124.20$, and some state
attains this value.
\end{enumerate}
\end{corollary}

\begin{proof}
(1) Take $X=\Vs$ on four qubits, so $n=255$, $d=16$, $F=4080$ and $|\Lines|=5355$, and $\delta=1575$, the degree of
$\W7$~\cite{Jonah2026,LiGuptaGanesh2026v2,Ye2026}. Then $T=211680$, $E_0=15$ and $E_1\approx61.85$. For
$E^*=21+16\sqrt6$, the list $21-16\sqrt6,(-3)^{14}$ has sum $-E^*$ and sum of squares $F-E^{*2}$, and it is the
extremal list of \cref{lem:cubic}; hence $G(E^*)=E^{*3}+(21-16\sqrt6)^3-14\cdot27=211680=T$, and
\cref{prop:magic} gives the upper bound. For attainment, the optimal assignment of \cref{sec:four} has an operator with
$(M_g+3I)(M_g^2-42M_g-1095I)=0$. Its eigenvalues therefore lie in $\{-3,\,21\pm16\sqrt6\}$, and $\tr M_g=0$ and
$\tr M_g^2=F$ fix the spectrum $\{21\pm16\sqrt6,(-3)^{14}\}$. A unit eigenvector $v$ for $E^*$ satisfies
$\sum_a|\bra vP_a\ket v|\ge\bra vM_g\ket v=E^*$. The stabiliser norm adds the identity term $1$, and the stabiliser
R\'enyi entropy of order $\tfrac12$ is $2\log_2$ of the stabiliser norm divided by $d$.
(2) The same argument applies to $X=\Qp9$, with $n=527$, $d=32$, $F=16864$, $|\Lines|=23715$ and $\delta=6975$, the
degree of $\Qp9$~\cite{Jonah2026,LiGuptaGanesh2026v2}. Here $T=1874880$, $E^*=45+56\sqrt2$, the extremal list is
$45-56\sqrt2,(-3)^{30}$, and the optimal assignment of \cref{sec:five} has $(M_g+3I)(M_g^2-90M_g-4247I)=0$.
\end{proof}

Ye~\cite{Ye2026} first proved the bound in (1), by the same spectral argument and in the rational form $60.1919$,
and observed its attainment numerically.

\section{Examples from two to six qubits}\label{sec:examples}

\Cref{tab:examples} lists, for each configuration, an optimal or best known assignment, the number of lines it
violates, the cubic trace of $M_g$ and the spectrum of $M_g$. In every row
$\viol(g)=|\Lines_X|/2-\tr(M_g^3)/(12d)$, as \cref{thm:trace} requires. The spectra are computed numerically and agree with the closed forms shown;
for $\W7$, $\Qp9$ and $X_{496}$ they are exact by \cref{cor:magic,thm:tight}.

\begin{table}[t]
\centering\footnotesize
\setlength{\tabcolsep}{4.5pt}
\renewcommand{\arraystretch}{1.18}
\begin{tabular}{@{}lrrrrrll@{}}
\toprule
$X$ & $N$ & $|X|$ & $|\Lines_X|$ & $\viol(g)$ & $\tr(M_g^3)$ & $\spec M_g$ & $\deg X$\\\midrule
$\Qp3$ & 2 & 9 & 6 & 1 & 96 & $5,\,(-1)^2,\,-3$ & $1$\\
$\W3$ & 2 & 15 & 15 & 3 & 216 & $3\pm2\sqrt3,\,(-3)^2$ & $3$\\\midrule
$\W5$ & 3 & 63 & 315 & 63 & 9072 & $21,\,(-3)^7$ & $63$\\
$\Qp5$ & 3 & 35 & 105 & 21 & 3024 & $9\pm4\sqrt2,\,(-3)^6$ & $21$\\
$\Qm5$ & 3 & 27 & 45 & 9 & 1296 & $9^2,\,(-3)^6$ & $9$\\\midrule
$\Qp7$ & 4 & 135 & 1575 & 315 & 90720 & $45,\,(-3)^{15}$ & $315$\\
$\Qm7$ & 4 & 119 & 1071 & 315 & 42336 & $(9\pm4\sqrt{23})^2,\,(-3)^{12}$ & $315$\\
$\W7$ & 4 & 255 & 5355 & 1575 & 211680 & $21\pm16\sqrt6,\,(-3)^{14}$ & $1575$\\\midrule
$X_{496}$ & 5 & 496 & 10880 & 480 & 1904640 & $124,\,(-4)^{31}$ & $480$\\
$\Qp9$ & 5 & 527 & 23715 & 6975 & 1874880 & $45\pm56\sqrt2,\,(-3)^{30}$ & $6975$\\
$\Qm9$ & 5 & 495 & 19635 & 7087 & 1048512 & $82.1^2,\,-13.3^2,\,-29.7^2,\,(-3)^{26}$ & $[6501,7087]$\\
$\W9$ & 5 & 1023 & 86955 & 31479 & 4607424 & $168.9,\,-23.7,\,-58.2,\,(-3)^{29}$ & $[28791,31479]$\\\midrule
$\W{11}$ & 6 & 4095 & 1396395 & 553140 & 111404160 & $483,\,3^{49},\,(-45)^{14}$ & $[527621,553140]$\\\bottomrule
\end{tabular}
\caption{\Cref{thm:trace} on configurations of two to six qubits. The assignment $g$ is optimal when the degree is
known and the best known one otherwise. Exponents are multiplicities. Intervals run from the best proved lower bound, given in the text, to the number of lines violated by $g$.}
\label{tab:examples}
\end{table}

\subsection{Two qubits}

The Peres--Mermin square is the hyperbolic quadric $\Qp3$, with nine observables and six lines, one of which has sign
$-1$. An optimal assignment violates one line and has $\tr M_g^3=96=6d\,(6-2)$. For the doily $\W3$, an optimal
assignment has $\tr M_g^3=216=12d\,(15/2-3)$, recovering $\deg\W3=3$.

\subsection{Three qubits}

For the three-qubit space the bound~\eqref{eq:spectral} reads
\[
  \deg\W5\ \ge\ \frac{315}{2}-\frac{63^{3/2}\cdot6}{12\sqrt7}=157.5-94.5=63 .
\]
Hoggar's $64$ lines in $\C^8$~\cite{Hoggar1998} form a symmetric informationally complete measurement covariant
under the three-qubit Pauli group, so a fiducial state $\psi$ has $|\ev{P}_\psi|^2=\tfrac19$ for all $63$
non-identity Paulis and is Pauli-flat on $\Vs$. By \cref{thm:tight} its sign pattern violates exactly $63$ lines,
which proves $\deg\W5=63$, the value found by SAT solving~\cite{Muller2024}, without a computer
search~\cite{JonahJ2,Donahue2026}. Moreover, the
map $g\mapsto\proj\psi$ defined by
\[
  M_g=24\proj\psi-3I
\]
is a bijection from the optimal assignments of $\W5$ onto the projectors onto fiducial vectors of such measurements,
with inverse $g(a)=3\ev{P_a}_\psi$. An optimal noncontextual assignment of the three-qubit space and a maximally magic
three-qubit state are thus the same object, which explains, alongside the split Cayley hexagon~\cite{Saniga2025},
why three qubits are special. The optimal assignment of \cref{tab:examples}, restricted to the quadrics, is again
optimal: it has $\tr M_g^3=3024$ on $\Qp5$ and $1296$ on $\Qm5$, that is $52.5-31.5=21$ and $22.5-13.5=9$ violated
lines, the degrees found in~\cite{deBoutray2022,Muller2024}. The quadrics carry no flat state, and correspondingly
$M_g+3I$ has rank two instead of one.

\subsection{Four qubits}\label{sec:four}

The hyperbolic quadric $\Qp7$ consists of the $135$ real symmetric non-identity Paulis. The real state
\begin{equation}\label{eq:psi4}
  \psi=\sqrt{\tfrac23}\,\bigl(\ket{+}^{\otimes4}-\ket{0}^{\otimes4}\bigr)=\tfrac1{\sqrt{24}}(-3,1,1,\dots,1)
\end{equation}
is Pauli-flat on $\Qp7$ with $\gamma=\tfrac13$. Indeed, an antisymmetric Pauli observable, with an odd number of
factors $Y$, has purely imaginary entries, so a real state has expectation $0$ on it. For a symmetric $P_a\ne I$
write $u=\ket+^{\otimes4}$ and $w=\ket0^{\otimes4}$, so that $\psi=\sqrt{2/3}\,(u-w)$ and
$\tfrac32\ev{P_a}_\psi=\bra uP_a\ket u-2\bra uP_a\ket w+\bra wP_a\ket w$. Here $\bra uP_a\ket u$ is $1$ if $P_a$ is a
product of $X$'s and identities and $0$ otherwise, $\bra wP_a\ket w$ is $1$ if $P_a$ is a product of $Z$'s and
identities and $0$ otherwise, and $\bra uP_a\ket w=\tfrac14(-1)^{y(a)/2}$, where $y(a)$ is the number of factors $Y$.
In every case the right-hand side is $\pm\tfrac12$, so $|\ev{P_a}_\psi|=\tfrac13$. Since~\eqref{eq:spectral} gives
$1575/2-135^{3/2}\cdot14/(12\sqrt{15})=787.5-472.5=315$, \cref{thm:tight} yields
\[
  \deg\Qp7=315,\qquad M_g=48\proj\psi-3I,\qquad \tr M_g^3=45^3-15\cdot27=90720 .
\]
Li, Gupta and Ganesh proved $\deg\Qp7=315$ first, from a SAT-certified classification~\cite{LiGuptaGanesh2026}, and
Cie\'sli\'nski found the vector~\eqref{eq:psi4} numerically as a state with $135$ equal non-zero Pauli
expectations~\cite{Cieslinski2026}. That the optimal assignments of $\Qp7$ are sign patterns of real flat states
was announced by Jonah~\cite{JonahJ4}; \cref{thm:tight} gives it at once.

For the elliptic quadric and the full space, \eqref{eq:spectral} gives only $\deg\Qm7\ge145$ and $\deg\W7\ge1451$.
The exact values $\deg\Qm7=315$ and $\deg\W7=1575$, which are the heuristic upper bounds of~\cite{Muller2025}, were
announced by Jonah~\cite{Jonah2026,JonahSSL} and obtained by Li, Gupta and Ganesh~\cite{LiGuptaGanesh2026v2}, and Ye proved
them in the Lean proof assistant~\cite{Ye2026}. By~\eqref{eq:trace} they state that
\[
  \tr(M_g^3)\le192\,(5355/2-1575)=211680\quad\text{for every }g:\Vs\to\{\pm1\}\text{ on four qubits},
\]
and $\tr(M_g^3)\le42336$ on $\Qm7$. Optimal assignments attaining these values have spectra
$\{21\pm16\sqrt6,(-3)^{14}\}$ and $\{(9\pm4\sqrt{23})^2,(-3)^{12}\}$. On $\W7$ the top eigenvalue is simple, and
\cref{cor:magic} turns the degree into the exact maximal Pauli $\ell_1$ norm of a four-qubit state. On $\Qm7$ it is
doubly degenerate, and no state is close to flat: a unit eigenvector $v$ for $9+4\sqrt{23}$ has
$\sum_{a\in\Qm7}|\ev{P_a}_v|\ge9+4\sqrt{23}>28.18$, so every admissible $\Lambda$ in \cref{prop:spectral} exceeds
$28.18$, and since $B$ is increasing, no bound of that form exceeds $297$.

\subsection{Five qubits}\label{sec:five}

Pauli-flat states also exist on configurations that are not classical geometries. Cie\'sli\'nski found a five-qubit
state with $496$ equal non-zero Pauli expectations~\cite{Cieslinski2026}; let $X_{496}$ be a set of $496$ labels of
this type, the support of such a state. Its induced configuration has $10880$ lines, and its points lie on $60$, $64$
or $68$ lines, so it is not a homogeneous geometry. For $n=496$ and $d=32$ the admissible value
$\Lambda=\sqrt{496\cdot31}=124$ is an integer, and~\eqref{eq:spectral} reads $\deg X_{496}\ge5440-4960=480$. The sign
pattern $g$ of the state violates exactly $480$ lines, so $\deg X_{496}=480$, as found by
Donahue~\cite{Donahue2026}. As equality holds, \cref{thm:tight}
gives $M_g=128\proj\psi-4I$ with $\psi$ flat on $X_{496}$ and $|\ev{P_a}_\psi|=\tfrac14$, so
$\tr M_g^3=124^3-31\cdot64=1904640$.

For $\Qp9$, \eqref{eq:spectral} gives $6426$. The degree is $6975$, announced by Jonah~\cite{Jonah2026} and confirmed
in~\cite{LiGuptaGanesh2026v2}; it equals the heuristic value of~\cite{Muller2025}. An optimal assignment has spectrum
$\{45\pm56\sqrt2,(-3)^{30}\}$, the same pattern as on $\W7$, which gives \cref{cor:magic}(2). For $\Qm9$ and $\W9$ the
degree is open:
\[
  6501\le\deg\Qm9\le7087,\qquad 28791\le\deg\W9\le31479 .
\]
The upper bounds are the heuristic values of~\cite{Muller2025}. For $\W9$, \eqref{eq:spectral} gives $28786$; averaging over Clifford images of $\Qm9$ gives
$\deg\W9\ge\lceil86955\cdot6501/19635\rceil=28791$.
For $\Qm9$, \eqref{eq:spectral} gives only $4873$; the bound $6501$ is Jonah's quaternionic form of
\cref{prop:spectral}~\cite{JonahJ2,Donahue2026}, which uses that every $M_g$ on an elliptic quadric commutes with an
antiunitary of square $-1$, so that its eigenvalues come in pairs. Jonah has announced the stronger bounds
$\deg\Qm9\ge6510$ and $\deg\W9\ge28830$~\cite{JonahJ4}. By~\eqref{eq:trace}, determining $\deg\Qm9$ amounts to
determining $\max_g\tr(M_g^3)$ over sign patterns on the $495$ points of $\Qm9$, a number between
$384\,(19635/2-7087)=1048512$ and $384\,(19635/2-6501)=1273536$. The best
known assignment has a doubly degenerate top eigenvalue, as on $\Qm7$.

\subsection{Six qubits}

\Cref{prop:tensor} builds six-qubit assignments from three-qubit ones. An optimal assignment $h_1$ of $\W5$ has
$m_{h_1}=I+M_{h_1}=24\proj\psi-2I$, with spectrum $\{22,(-2)^7\}$, so $\tau(h_1)=(22^3-7\cdot8)/8=1324$. Its tensor
square $h$ has $\tau(h)=1324^2=1752976$, and~\eqref{eq:tau} with $N=6$ gives
\[
  \viol(h)=\frac{1396395}{2}-\frac{1752976-12288+2}{12}=553140,
\]
the heuristic value of~\cite{Muller2025}. With \cref{cor:W},
\[
  527621\le\deg\W{11}\le553140,\qquad 0.755<\varepsilon(\W{11})<0.793 .
\]
The operator $M_h=m_{h_1}\otimes m_{h_1}-I$ has spectrum $\{483,3^{49},(-45)^{14}\}$, far from the rank-one form of
\cref{thm:tight}, in agreement with the absence of Pauli-covariant symmetric informationally complete measurements in
dimension $64$.

\section{Conclusion}\label{sec:conclusion}

\subsection{Summary and open questions}

The contextuality degree of an induced configuration is an extremal third moment of a signed sum of its
observables. One positive-semidefinite inequality turns this into a lower bound for every such configuration, the
bound is exact precisely when a Pauli-flat state exists, and optimal noncontextual assignments and maximally magic
states then coincide. For the symplectic polar spaces the bound drives the tolerated error per context to one.

\Cref{tab:examples} raises two questions. First, from three qubits on, every optimal operator beyond the flat cases is
$-3I$ plus a matrix of rank two or four, and the best known five-qubit operators differ from $-3I$ by a matrix of rank
three or six. Is the rank of $M_g+3I$ small at every optimal assignment, and can this be used to compute degrees beyond
the reach of SAT solvers and heuristics? Second, apart from the Peres--Mermin square, the tolerated errors $\varepsilon=2\deg/|\Lines|$ of the polar spaces and
quadrics of known degree in \cref{tab:examples} take only the values $\tfrac25$
(on $\W3$, $\W5$, $\Qp5$, $\Qm5$, $\Qp7$) and $\tfrac{10}{17}$ (on $\Qm7$, $\W7$, $\Qp9$) across geometries of two to
five qubits, and a structural explanation would be welcome. On the side of magic,
\cref{cor:magic} shows that every new exact degree of a symplectic polar space or quadric gives the exact maximum of
a Pauli $\ell_1$ norm, provided an optimal operator has a simple top eigenvalue.

\subsection{Formal verification}

The trace identity, the spectral bound and its equality case, the bound for the symplectic polar spaces, the tensor
rule, \cref{prop:magic,cor:magic} and the exact degrees used above are formalised in the Lean~4 proof assistant with
the Mathlib library, starting from the Pauli operators as explicit complex matrices. The formal proofs, the
assignments of \cref{tab:examples} and the programs that recompute the table are in version~2.0 of
\url{https://github.com/WordsonRobert/pauli_contextuality}, archived at
\href{https://doi.org/10.5281/zenodo.25558766}{doi:10.5281/zenodo.25558766}; \cref{app:lean} maps the formal statements to the results.

\section*{Acknowledgements}
This work was supported in part by the Slovak VEGA grant agency, Project Number 2/0043/24.

\section*{Use of AI tools}
Generative AI (Claude, Anthropic) assisted with proof development, the Lean~4 and Python code, the literature search
and the drafting of the text. The authors reviewed all statements, proofs and code and take full responsibility for
the content.

\appendix

\section{How the formal proofs correspond to the results}\label{app:lean}

\paragraph{What is checked.} Lean~4 is a proof assistant: it accepts a proof only if a small trusted program, the
kernel, checks every inference down to the axioms. The development uses Lean~4.31 and the Mathlib library. The Pauli
operator $P_{(x|z)}$ is defined as the explicit $2^N\times2^N$ complex matrix $i^{x\cdot z}X^xZ^z$; the induced
configuration of a finite set of labels is the set of all its commuting triples of distinct labels with zero sum;
the sign of a line is read off the product of its three matrices; and the degree is the minimum, over all
assignments, of the number of violated lines. Every formal statement is therefore about these objects themselves.

\paragraph{Two levels of trust.} A theorem is \emph{kernel-checked} if its proof uses only the three standard
axioms of Lean (propositional extensionality, the axiom of choice and soundness of quotients). Some finite facts,
such as the number of lines that a given assignment violates, are established by evaluating a program. Such a step,
written \texttt{native\_decide} in Lean, asks the kernel to accept the compiled evaluation of a decidable statement
about finite data, so the trusted base then also contains the Lean compiler. An audit run at the end of every build
lists, for each theorem, the axioms it uses and the number of such evaluations it trusts, and rejects anything else,
in particular any unproved step. In the whole development $571$ theorems are audited: $397$ are kernel-checked and
$174$ also trust finite evaluations.

\paragraph{Correspondence.} \Cref{tab:lean} gives, for each result, the Lean theorems that state it and their level
of trust. The general theorems are kernel-checked; finite evaluations enter only in statements about one specific
configuration.

\begin{table}[!ht]
\centering\small
\renewcommand{\arraystretch}{1.15}
\begin{tabular}{@{}>{\raggedright\arraybackslash}p{0.30\textwidth}>{\raggedright\arraybackslash}p{0.50\textwidth}>{\raggedright\arraybackslash}p{0.14\textwidth}@{}}
\toprule
result & Lean theorems & trust\\\midrule
\Cref{thm:trace} & \lname{Spectral.trace\_cube\_comm}, \lname{Spectral.trace\_cube\_viol} & kernel\\
\Cref{prop:spectral} & \lname{Spectral.rayleigh}, \lname{Spectral.spectral\_lower} & kernel\\
\Cref{thm:tight} & \lname{Spectral.tight\_of\_flat}, \lname{Spectral.tight\_converse}, \lname{Spectral.tight\_iff} &
kernel\\
\Cref{cor:W} & \lname{Spectral.lines\_W}, \lname{Spectral.W\_lower}, \lname{Spectral.rho\_tendsto\_half} & kernel\\
\Cref{prop:tensor} & \lname{Spectral.tau\_mul} & kernel\\
\Cref{lem:cubic,prop:magic} & \lname{Spectral.sharp\_cube\_lower}, \lname{Spectral.magic\_of\_deg} & kernel\\
\Cref{cor:magic}(1) & \lname{Spectral.stabnorm\_W4\_le}, \lname{Spectral.stabnorm\_W4\_attained} & 1 and 3\\
\Cref{cor:magic}(2) & \lname{Spectral.stabnorm\_QP9\_le}, \lname{Spectral.stabnorm\_QP9\_attained} & 4 and 7\\\midrule
$\deg\W3=3$, $\deg\Qp5=21$, $\deg\Qm5=9$ & \lname{Spectral.W3\_eq\_3}, \lname{Spectral.Qp5\_eq\_21},
\lname{Spectral.Qm5\_eq\_9} & 5, 10, 10\\
$\deg\W5=63$ & \lname{Spectral.W5\_eq\_63} & 1\\
$\deg\Qp7=315$, flatness of~\eqref{eq:psi4} & \lname{Spectral.Qplus7\_eq\_315\_flat}, \lname{Spectral.Qplus7\_flat}
& 4 and 1\\
$\deg\Qm7=315$, $\deg\W7=1575$, $\deg\Qp9=6975$ & \lname{SectionSquare.Qminus7\_eq\_315},
\lname{SectionSquare.W7\_eq\_1575}, \lname{SectionSquare.QPs5\_eq\_6975} & 8, 2, 2\\
$X_{496}$: $10880$ lines, degree $480$ & \lname{Spectral.X496\_lines}, \lname{Spectral.X496\_eq\_480} & 2 and 4\\
lower bounds $1451$, $28791$, $527621$ & \lname{Spectral.W7\_ge\_1451}, \lname{SectionSquare.W9\_ge\_sq},
\lname{SectionSquare.W11\_ge\_sq} & kernel\\
lower bound $6501$ on $\Qm9$ & \lname{SectionSquare.QMs4\_ge} & kernel\\
upper bounds $31479$, $7087$, $553140$ & \lname{Spectral.W9\_le\_31479}, \lname{Spectral.Qm9\_le\_7087},
\lname{Spectral.W11\_le} & 1, 1, 2\\\bottomrule
\end{tabular}
\caption{Results and the Lean theorems that state them. ``Kernel'' means kernel-checked from the standard axioms; a
number is the count of finite evaluations that the proof trusts.}
\label{tab:lean}
\end{table}

\paragraph{Remarks on individual entries.} The formal version of \cref{cor:W} is the slightly weaker inequality
$\deg\W{2N-1}/|\Lines|\ge\tfrac12-2^{-N/2}$, which follows from \cref{cor:W} because $\sqrt{d+1}/(d+2)\le1/\sqrt d$;
the convergence $\deg\W{2N-1}/|\Lines|\to\tfrac12$ is a separate theorem. The formal proof of $\deg\W5=63$ combines
the kernel-checked bound~\eqref{eq:spectral} with an explicit assignment violating $63$ lines, rather than with a
Hoggar fiducial. The lower bounds $\deg\Qm7\ge315$ and $\deg\W7\ge1575$ come from Ye's kernel-checked Lean
library~\cite{Ye2026}, which the development includes, adapted to the same versions of Lean and Mathlib, together
with a translation between Ye's encoding of signs and the one used here; the translation is one of the finite
evaluations counted in the table. The lower bound $\deg\Qp9\ge6975$ is derived in the development from
$\deg\W7\ge1575$ by averaging over symplectic sections. The bound $\deg\Qm9\ge6501$ is proved in the development by a different route, the section--square inequality of
Jonah~\cite{JonahSSL}, which reaches the same number. Upper bounds are explicit assignments whose violated lines
are counted. In \cref{cor:magic}, the polynomial identities satisfied by the optimal operators are verified on their
Pauli coefficients, one integer identity per Pauli label.

\bibliographystyle{quantum}
\bibliography{refs}

\end{document}